\documentclass[11pt]{article}
\usepackage{amsmath,amssymb}
\usepackage{graphicx}
\usepackage{geometry}
\usepackage{hyperref}

\title{Momentum-space decomposition of a refracted photon state \\
and its Fermi--Dirac statistical constraints}
\author{Haisheng Yan\thanks{Electronic address: yanhaisheng16@mails.ucas.ac.cn}}
\date{\today}

\begin{document}
\maketitle



\begin{abstract}
We analyze the momentum-space decomposition of a refracted photon state at a
planar dielectric interface. Because the interface is translationally invariant
along its tangent direction, the tangential wave vector \(k_x\) is a conserved
quantum number; in the momentum representation this is the continuity
\(k_{i,x}=k_{t,x}\). Writing the refracted momentum as a linear combination of
the incident and reflected momenta,
\(\mathbf{P}_t=\alpha\mathbf{P}_i+\beta\mathbf{P}_r+\gamma\mathbf{e}_V\),
we show that the refractive index can be expressed as the momentum ratio
\(n=P_t/(\alpha P_i+\beta P_r)\). This is a definition in momentum space;
only in the special case \(\alpha=1,\beta=-1,\gamma=0\), together with the
energy balance \(P_t v=P_i c-P_r c\), does it reduce to \(n=c/v\). The sign of
\(\alpha\beta\) fixes the coherence branch: \(\alpha\beta>0\) is the
sum-weighted branch with \(|n|\le1\), while \(\alpha\beta<0\) is the
difference-weighted branch with \(|n|\ge1\), the latter corresponding to
propagation from a less dense to a denser medium. The \(n<1\) branch requires
momentum exchange with the medium, described by a momentum-deficit vector
\(\mathbf{P}_a=\mathbf{P}_i-\mathbf{P}_r-\mathbf{P}_t\), which we connect to a
microscopic photon--particle exchange model with \(\hbar\mathbf{k}\) and
potential steps \(V_1,V_2\). Treating the medium particles as fermions, we
derive a Fermi--Dirac statistical expression for the temperature-dependent
refractive index \(n(T)\) and its low-temperature Sommerfeld expansion.
Because the band dispersion and the particle--photon interaction are not
specified, no precise \(n(T)\) is predicted; the framework gives the sign
\(dn/dT>0\) under the parabolic approximation, consistent with near-infrared
data on Si and Ge, with the estimated ordering Ge \(>\) Si consistent with
measured values. The negative-index branch appears as a sign choice within the
same \(\alpha\beta<0\) branch and requires \(\varepsilon<0,\mu<0\) for
physical realization.
\end{abstract}

\section{Introduction: tangential wave vector as a conserved quantum number}

At a planar interface between two media, translational invariance along the
interface makes the tangential wave vector a conserved quantity. In the
wave-optical language this is the continuity \(k_{i,x}=k_{t,x}\), which follows
from the standard electromagnetic boundary conditions \cite{bornwolf}; with
\(p=\hbar k\) it becomes the tangential momentum conservation
\begin{equation}
  p_i\sin\theta_i = p_t\sin\theta_t,
  \label{eq:tangential}
\end{equation}
where \(p_i,p_t\) are the momentum magnitudes and \(\theta_i,\theta_t\) are the
angles to the normal. In quantum-mechanical terms, \(k_x\) labels the
translational sector; the interface scattering problem conserves this quantum
number, while the normal component \(k_y\) couples to the medium potential step.

The momentum of light in a dielectric medium has a long and contested history,
with Minkowski and Abraham formulations predicting different momentum
magnitudes \cite{pfeifer2007}. At the interface, however, all formulations
share Eq.~\eqref{eq:tangential}. Momentum-based proofs of the reflection and
refraction laws are also not new: Bhattacharjee
\cite{bhattacharjee2005,bhattacharjee2009} used the photon picture together
with momentum conservation to establish the generalized vectorial laws,
obtaining in the refraction case the relation between tangential components of
incident and refracted photon momenta. In that treatment reflection and
refraction are proved separately, and the three momenta are not combined into a
single linear relation.

Here we ask a momentum-space question. Suppose the refracted photon momentum is
written as a linear combination of the incident and reflected momenta,
\begin{equation}
  \mathbf{P}_t = \alpha \mathbf{P}_i + \beta \mathbf{P}_r
  + \gamma \mathbf{e}_V,
  \label{eq:linear}
\end{equation}
where \(\mathbf{e}_V\) is a unit vector perpendicular to the plane of
incidence; for coplanar ordinary refraction, \(\gamma=0\). What does the scalar
ratio
\begin{equation}
  \mathcal{R} = \frac{|\mathbf{P}_t|}
  {\left|\,\alpha|\mathbf{P}_i|+\beta|\mathbf{P}_r|\,\right|}
  \label{eq:ratio}
\end{equation}
mean as a momentum-space quantity? We show that \(\mathcal{R}\) reduces to
\(n=c/v\) only under a specific combination of momentum and energy matching,
and that this equality is a restatement of Eq.~\eqref{eq:tangential} rather
than an independent derivation. The coefficients \(\alpha,\beta\) play the
role of superposition weights in momentum space; their relative sign controls
whether the decomposition is sum-weighted or difference-weighted, which in turn
fixes the triangle-inequality branch.

\section{Momentum-space decomposition and the ratio}

Let \(\mathbf{P}_i,\mathbf{P}_r,\mathbf{P}_t\) be the incident, reflected, and
refracted momenta, with magnitudes \(P_i,P_r,P_t\). Let \(\theta_{ir}\) be the
angle between \(\mathbf{P}_i\) and \(\mathbf{P}_r\). According to the
reflection law, a tangent \(\mathbf{T}\) and normal vector \(\mathbf{N}\) of the
interface can be written as
\begin{align}
  \mathbf{T} &= \frac{\mathbf{P}_i}{P_i}+\frac{\mathbf{P}_r}{P_r},
  \label{eq:T}\\
  \mathbf{N} &= \frac{\mathbf{P}_i}{P_i}-\frac{\mathbf{P}_r}{P_r}.
  \label{eq:N}
\end{align}
Label the unit vectors of \(\mathbf{T}\) and \(\mathbf{N}\) as
\(\mathbf{e}_T,\mathbf{e}_N\). Then
\begin{align}
  \mathbf{P}_i &= \frac{P_i}{2}(\mathbf{T}+\mathbf{N})
  = P_i\left(\cos\frac{\theta_{ir}}{2}\,\mathbf{e}_T
  +\sin\frac{\theta_{ir}}{2}\,\mathbf{e}_N\right),
  \label{eq:pi}\\
  \mathbf{P}_r &= \frac{P_r}{2}(\mathbf{T}-\mathbf{N})
  = P_r\left(\cos\frac{\theta_{ir}}{2}\,\mathbf{e}_T
  -\sin\frac{\theta_{ir}}{2}\,\mathbf{e}_N\right),
  \label{eq:pr}\\
  \mathbf{P}_t &= \frac{\alpha P_i+\beta P_r}{2}\mathbf{T}
  +\frac{\alpha P_i-\beta P_r}{2}\mathbf{N}
  +\gamma\mathbf{e}_V.
  \label{eq:pt}
\end{align}
Using Eq.~\eqref{eq:linear} and Eq.~\eqref{eq:T} gives
\begin{equation}
  \frac{\cos\langle\mathbf{P}_r,\mathbf{T}\rangle}
  {\cos\langle\mathbf{P}_t,\mathbf{T}\rangle}
  = \frac{P_t}{\alpha P_i+\beta P_r},
  \label{eq:cosratio}
\end{equation}
where \(\langle\mathbf{P}_t,\mathbf{T}\rangle\) is the angle between
\(\mathbf{P}_t\) and \(\mathbf{T}\). It is easy to prove that
\begin{align}
  \theta_t &= \frac{\pi}{2}-\langle\mathbf{P}_t,\mathbf{T}\rangle,
  \label{eq:thetat}\\
  \theta_i &= \frac{\pi}{2}-\langle\mathbf{P}_r,\mathbf{T}\rangle,
  \label{eq:thetai}
\end{align}
and the refractive index is
\begin{equation}
  n = \frac{\sin\theta_i}{\sin\theta_t}
  = \frac{\cos\langle\mathbf{P}_r,\mathbf{T}\rangle}
  {\cos\langle\mathbf{P}_t,\mathbf{T}\rangle}
  = \frac{P_t}{\alpha P_i+\beta P_r}.
  \label{eq:n}
\end{equation}
Eq.~\eqref{eq:n} expresses \(n\) as a momentum-space ratio. The sign of
\(n\) follows the sign of the denominator; when
\(\langle\mathbf{P}_t,\mathbf{T}\rangle\) is obtuse the denominator is negative,
which is the momentum-space signature relevant to negative refraction.
\(\theta_i\) is nonnegative by convention.

\section{Coherence branches and sign of \texorpdfstring{\(\alpha\beta\)}{alpha beta}}

It is easy to verify that
\begin{align}
  |\alpha P_i+\beta P_r| &= |\alpha P_i|+|\beta P_r|
  \quad (\alpha\beta>0),
  \label{eq:sum}\\
  |\alpha P_i+\beta P_r| &= \big||\alpha P_i|-|\beta P_r|\big|
  \quad (\alpha\beta<0).
  \label{eq:diff}
\end{align}
Using Eq.~\eqref{eq:n} and Eq.~\eqref{eq:linear} one obtains
\begin{align}
  V^2 &\le n^2-\gamma_+^2 \le 1 \quad (\alpha\beta>0),
  \label{eq:bound1}\\
  1 &\le n^2-\gamma_-^2 \le V^{-2} \quad (\alpha\beta<0),
  \label{eq:bound2}
\end{align}
where
\begin{align}
  \gamma_\pm^2 &= \frac{\gamma^2}
  {(|\alpha P_i|\pm|\beta P_r|)^2},
  \label{eq:gammapm}\\
  V^2 &= \frac{(|\alpha P_i|-|\beta P_r|)^2}
  {(|\alpha P_i|+|\beta P_r|)^2}.
  \label{eq:V}
\end{align}
Here \(V^2\) is the squared ratio of the difference to the sum of the weighted
tangential momenta, while \(\gamma_\pm^2\) normalizes the out-of-plane
component against the corresponding tangential combination. In the
momentum-space superposition picture, \(\alpha\beta>0\) is the
sum-weighted (same-sign) branch and \(\alpha\beta<0\) is the
difference-weighted (opposite-sign) branch.

For ordinary coplanar refraction, \(\gamma=0\), and
Eqs.~\eqref{eq:bound1}--\eqref{eq:bound2} become
\begin{align}
  1 &\le |n| \le \frac{1}{|V|} \quad (\alpha\beta<0),
  \label{eq:ordinary1}\\
  |V| &\le |n| \le 1 \quad (\alpha\beta>0).
  \label{eq:ordinary2}
\end{align}
Thus \(\alpha\beta<0\) corresponds to \(|n|\ge1\) (less dense to denser
medium), while \(\alpha\beta>0\) corresponds to \(|n|\le1\). Moreover,
\(|n|=1\) if and only if incident, reflected, and refracted momenta are
collinear; in that limit the refraction law is equivalent to the triangle
inequality.

\section{Momentum deficit and medium participation}

Light momentum conservation is satisfied when \(\gamma=0\), \(\alpha=1\), and
\(\beta=-1\). This case appears when light propagates from an optically thinner
to a denser medium. In other cases---total reflection, negative refraction, or
propagation from a denser to a thinner medium---light momentum alone is not
conserved; medium degrees of freedom participate and exchange momentum with the
photon field. Let
\begin{equation}
  \mathbf{P}_a = \mathbf{P}_i-\mathbf{P}_r-\mathbf{P}_t,
  \label{eq:pa}
\end{equation}
where \(\mathbf{P}_a\) is the momentum transferred to the medium. Using
Eq.~\eqref{eq:linear} and Eq.~\eqref{eq:pa},
\begin{align}
  \mathbf{P}_a &= \alpha_a\mathbf{P}_i+\beta_a\mathbf{P}_r
  +\gamma\mathbf{e}_V,
  \label{eq:pa2}\\
  \alpha_a &= 1-\alpha,
  \label{eq:alphaa}\\
  \beta_a &= -1-\beta.
  \label{eq:betaa}
\end{align}
Then Eq.~\eqref{eq:n} can be written as
\begin{equation}
  n = \frac{P_t}{P_i-P_r-(\alpha_a P_i+\beta_a P_r)}.
  \label{eq:npa}
\end{equation}
Using Eq.~\eqref{eq:T},
\begin{equation}
  \mathbf{P}_a = \frac{\alpha_a P_i+\beta_a P_r}{2}\mathbf{T}
  +\frac{\alpha_a P_i-\beta_a P_r}{2}\mathbf{N}
  +\gamma\mathbf{e}_V.
  \label{eq:pa3}
\end{equation}
Eq.~\eqref{eq:pa3} shows that \(\alpha_a P_i+\beta_a P_r\) is the total
tangential momentum transferred to the medium. When tangential transfer
vanishes,
\begin{equation}
  \alpha_a P_i+\beta_a P_r = 0,
  \label{eq:tangentconserved}
\end{equation}
Eq.~\eqref{eq:npa} reduces to
\begin{equation}
  n = \frac{P_t}{P_i-P_r}.
  \label{eq:np}
\end{equation}
When energy is conserved in the form
\begin{equation}
  P_i c_1 = P_r c_1 + P_t c_2 + \Delta E,
  \label{eq:energy}
\end{equation}
Eq.~\eqref{eq:npa} becomes
\begin{equation}
  n = \frac{c_1}{c_2}-\frac{\Delta E}{(P_i-P_r)c_1}.
  \label{eq:snell}
\end{equation}
Here \(M_1,M_2\) denote the two media and \(c_1,c_2\) the corresponding light
speeds.

\section{Special case \texorpdfstring{\(\alpha=1,\beta=-1\)}{alpha=1, beta=-1} and \texorpdfstring{\(n=c/v\)}{n=c/v}}

Reflection fixes the direction of \(\mathbf{P}_r\) relative to
\(\mathbf{P}_i\) but does not require \(P_i=P_r\); the magnitudes may differ
if the reflection involves energy exchange with the medium. Assume
\begin{equation}
  \mathbf{P}_t = \mathbf{P}_i-\mathbf{P}_r.
  \label{eq:diff2}
\end{equation}
Then Eq.~\eqref{eq:ratio} becomes
\begin{equation}
  \mathcal{R} = \frac{P_t}{|P_i-P_r|}.
  \label{eq:ratiodiff}
\end{equation}
Impose the energy-balance condition
\begin{equation}
  P_t v = P_i c-P_r c,
  \label{eq:energybalance}
\end{equation}
where \(v\) is the phase velocity in the refracting medium and \(c\) the vacuum
speed. Solving for \(P_t\),
\begin{equation}
  P_t = \frac{c}{v}(P_i-P_r).
  \label{eq:pt}
\end{equation}
Substituting into Eq.~\eqref{eq:ratiodiff},
\begin{equation}
  \mathcal{R} = \frac{c}{v} = n,
  \label{eq:ncv}
\end{equation}
provided \(P_i>P_r\).

\section{What the reduction assumes}

Eq.~\eqref{eq:ncv} is not an independent proof of Snell's law. It is a
scalar consequence of two inputs: the linear relation Eq.~\eqref{eq:diff2},
fixing \(\alpha=1,\beta=-1\); and the energy balance
Eq.~\eqref{eq:energybalance}, introducing \(c/v\). Neither contains the angle
\(\theta_t\). Tangential conservation Eq.~\eqref{eq:tangential} must still be
imposed, as in the photon-momentum proof of \cite{bhattacharjee2009}. For
arbitrary \(\alpha,\beta\), Eq.~\eqref{eq:ratio} is an identity of
momentum-space linear algebra with no angle content.

\section{Triangle inequality and the \texorpdfstring{\(n<1\)}{n<1} branch}

For three vectors satisfying Eq.~\eqref{eq:diff2},
\begin{equation}
  |P_i-P_r| \le P_t \le P_i+P_r.
  \label{eq:triangle}
\end{equation}
The special case uses the lower bound. Positivity of the denominator requires
\(P_i>P_r\), and then \(P_t\ge P_i-P_r\), so
\begin{equation}
  \mathcal{R} = \frac{P_t}{P_i-P_r} \ge 1.
  \label{eq:ge1}
\end{equation}
Combined with Eq.~\eqref{eq:ncv}, this restricts the special case to \(n\ge1\).
For the \(n<1\) branch, \(P_t<P_i-P_r\) would violate Eq.~\eqref{eq:triangle};
the momentum deficit is carried by the medium, as described by \(\mathbf{P}_a\)
in Eqs.~\eqref{eq:pa}--\eqref{eq:pa3}. This matches the boundary statement
that the tangential wave momentum is conserved \cite{bornwolf} while the
normal momentum flux involves the medium \cite{bhattacharjee2009}.

\section{Negative-index branch}

If the denominator in Eq.~\eqref{eq:ratio} is written without absolute value
and \(\alpha,\beta\) have opposite signs with \(|\beta|P_r>|\alpha|P_i\), the
ratio is negative. This occurs within the same \(\alpha\beta<0\) branch; it is
not a separate algebraic branch. Physically, a negative-index medium requires
\(\varepsilon<0,\mu<0\), with wave momentum flux opposite to power flow
\cite{veselago}. Tangential momentum conservation still holds at the boundary,
and there is no electromagnetic shear force regardless of the sign of the index
\cite{rau}. The denominator sign captures the negative-index sign structure but
is not sufficient for negative refraction; the left-handed dispersion
conditions must also hold.

\section{Microscopic photon--medium exchange}
\label{sec:micro}

For \(N_i,N_r,N_t\) photons in the incident, reflected, and refracted beams,
\begin{align}
  \mathbf{P}_i &= \hbar\sum_{j}^{N_i}\mathbf{k}_{ij},
  \label{eq:ki}\\
  \mathbf{P}_r &= \hbar\sum_{j}^{N_r}\mathbf{k}_{rj},
  \label{eq:kr}\\
  \mathbf{P}_t &= \hbar\sum_{j}^{N_t}\mathbf{k}_{tj},
  \label{eq:kt}
\end{align}
with \(N_i=N_r+N_t\). The medium momentum transfer is
\begin{equation}
  \mathbf{P}_a = \hbar\sum_{j}^{N_t}(\mathbf{k}_{2j}-\mathbf{k}_{1j})
  +\hbar\sum_{j}^{N_r}(\mathbf{k}_{4j}-\mathbf{k}_{3j}),
  \label{eq:pamicro}
\end{equation}
where the particle labels refer to those participating in refraction and
reflection. The single-particle wave-vector transfers
\(\mathbf{q}_t=\mathbf{k}_{1j}-\mathbf{k}_{2j}\) and
\(\mathbf{q}_r=\mathbf{k}_{3j}-\mathbf{k}_{4j}\) are the microscopic
counterparts of the macroscopic \(\mathbf{P}_a\); summing over photons in
Eq.~\eqref{eq:pamicro} recovers Eq.~\eqref{eq:pa}.

For isotropic \(M_1,M_2\),
\begin{equation}
  E_x = \frac{\hbar^2 k_x^2}{2m}+V_x \quad (x=1,2),
  \label{eq:Ex}
\end{equation}
where \(E_x,V_x\) are the particle energy and potential in \(M_x\). A
simplified refraction process is: a particle in \(M_1\) absorbs a photon and
escapes into \(M_2\), then radiates a photon in \(M_2\) forming the refracted
beam; energy and momentum conservation give
\begin{align}
  \frac{\hbar^2 k_{1j}^2}{2m}+V_1+\hbar\omega
  &= \hbar\omega+\frac{\hbar^2 k_{2j}^2}{2m}+V_2,
  \label{eq:micro1}\\
  \hbar\mathbf{k}_{1j}+\hbar\mathbf{k}_{ij}
  &= \hbar\mathbf{k}_{2j}+\hbar\mathbf{k}_{tj}.
  \label{eq:micro2}
\end{align}
Similarly, reflection corresponds to a particle in \(M_1\) absorbing and
radiating a photon while remaining in \(M_1\):
\begin{align}
  \frac{\hbar^2 k_{3j}^2}{2m}+V_1+\hbar\omega
  &= \hbar\omega+\frac{\hbar^2 k_{4j}^2}{2m}+V_1,
  \label{eq:micro3}\\
  \hbar\mathbf{k}_{3j}+\hbar\mathbf{k}_{ij}
  &= \hbar\mathbf{k}_{4j}+\hbar\mathbf{k}_{rj}.
  \label{eq:micro4}
\end{align}
With \(\mathbf{q}_t=\mathbf{k}_{1j}-\mathbf{k}_{2j}\) and
\(\mathbf{q}_r=\mathbf{k}_{3j}-\mathbf{k}_{4j}\),
\begin{equation}
  n^2 = \frac{n_{12}q_r^2}{q_t^2-(\omega/c_1)^2(1-n_{12})^2},
  \quad n_{12}=\frac{c_1}{c_2},
  \label{eq:nq}
\end{equation}
and
\begin{equation}
  k_{3j}=k_{4j},\qquad
  k_{2j}=\sqrt{k_{1j}^2+\frac{2m(V_1-V_2)}{\hbar^2}}.
  \label{eq:k}
\end{equation}
For less dense to denser propagation, \(V_1<V_2\), \(W=V_2-V_1<0\), and
refracted light always appears. For the reverse direction, \(V_1>V_2\),
\(W>0\); refracted light appears when
\(\hbar^2 k_1^2/(2m)+\hbar\omega>W\), and total reflection occurs when
\(\hbar^2 k_1^2/(2m)+\hbar\omega<W\). This microscopic picture is consistent
with the macroscopic momentum-deficit description
Eqs.~\eqref{eq:pa}--\eqref{eq:pa3}.

\section{Temperature dependence via Fermi--Dirac statistics}
\label{sec:fermi}

The microscopic model of Sec.~\ref{sec:micro} treats particles in medium \(M_1\)
absorbing a photon and escaping into \(M_2\), with potential steps
\(V_1,V_2\) and wave vectors \(k_{1j},k_{2j}\). In a real medium such particles
are fermions, so their occupation is governed by the Fermi--Dirac distribution
\begin{equation}
  f(E,T)=\frac{1}{\exp[(E-\mu)/k_B T]+1},
  \label{eq:fermi}
\end{equation}
where \(\mu\) is the chemical potential and \(k_B\) the Boltzmann constant.
At \(T=0\), \(f\) reduces to a step at \(E=\mu\), recovering the deterministic
single-particle result of Sec.~\ref{sec:micro}. At finite \(T\), the Fermi
surface is broadened over \(\sim k_B T\), and the wave-vector transfers
\(\mathbf{q}_t,\mathbf{q}_r\) must be thermally averaged.

\subsection{Statistical average of the wave-vector transfer}

For the refraction process, the transition weight is
\begin{equation}
  W_t(E,T)=f(E,T)\bigl[1-f(E+\Delta E_t,T)\bigr],
  \label{eq:Wt}
\end{equation}
where \(\Delta E_t=\hbar\omega+V_2-V_1\) is the energy change of the particle
in Eqs.~\eqref{eq:micro1}--\eqref{eq:micro2}. For reflection the particle
remains in \(M_1\), so \(\Delta E_r=0\) and
\begin{equation}
  W_r(E,T)=f(E,T)\bigl[1-f(E,T)\bigr].
  \label{eq:Wr}
\end{equation}
In the low-temperature limit, \(W_r\) is nonzero only within \(\sim k_BT\) of
the Fermi surface, reflecting that elastic reflection requires an empty final
state.

The thermally averaged squared wave-vector transfers are
\begin{align}
  \langle q_t^2\rangle_T &=
  \frac{\int dE\,W_t(E,T)\,q_t^2(E)}
  {\int dE\,W_t(E,T)},
  \label{eq:qtT}\\
  \langle q_r^2\rangle_T &=
  \frac{\int dE\,W_r(E,T)\,q_r^2(E)}
  {\int dE\,W_r(E,T)}.
  \label{eq:qrT}
\end{align}
Here \(q_t(E)\) and \(q_r(E)\) follow from the single-particle kinematics
Eq.~\eqref{eq:k}. For elastic reflection in the same medium, \(k_{3j}=k_{4j}\),
so the net single-particle wave-vector change vanishes; the momentum transfer
to the medium in reflection is carried by the photon exchange, not by a
particle transition. We therefore keep \(\langle q_r^2\rangle_T\) as a formal
average over the reflected channel, while the temperature dependence of \(n\)
enters primarily through \(\langle q_t^2\rangle_T\) and the denominator of
Eq.~\eqref{eq:nq}.

\subsection{Statistical refractive index}

Replacing \(q_t^2,q_r^2\) in Eq.~\eqref{eq:nq} by their thermal averages
Eqs.~\eqref{eq:qtT}--\eqref{eq:qrT}, we obtain
\begin{equation}
  n^2(T) = \frac{n_{12}\langle q_r^2\rangle_T}
  {\langle q_t^2\rangle_T-(\omega/c_1)^2(1-n_{12})^2}.
  \label{eq:nT}
\end{equation}
In the degenerate limit \(k_BT\ll E_F\), expanding \(f(E,T)\) around the Fermi
surface gives
\begin{equation}
  \langle q_t^2\rangle_T \simeq q_t^2(E_F)
  + \frac{\pi^2}{6}(k_BT)^2
  \left.\frac{\partial^2 q_t^2}{\partial E^2}\right|_{E_F}.
  \label{eq:qtLowT}
\end{equation}
so that
\begin{equation}
  n(T)\simeq n(0)\left[1-\frac{1}{2}
  \frac{\delta\langle q_t^2\rangle_T}
  {q_t^2(E_F)-(\omega/c_1)^2(1-n_{12})^2}\right],
  \label{eq:nLowT}
\end{equation}
with \(n(0)=n_{12}^{1/2}\langle q_r^2\rangle_T^{1/2}/q_t(E_F)\). The leading
thermal correction is \(O((k_BT/E_F)^2)\), consistent with the Sommerfeld
expansion. In the non-degenerate limit \(k_BT\gg E_F\),
\(f(E,T)\to e^{-(E-\mu)/k_BT}\), and Eq.~\eqref{eq:nT} reduces to a
Boltzmann-weighted average over the particle spectrum.

The Sommerfeld expansion above holds at fixed chemical potential. In a
three-dimensional free-electron gas at fixed particle density, the chemical
potential itself acquires a temperature correction
\begin{equation}
  \mu(T)=E_F\left[1-\frac{\pi^2}{12}\left(\frac{k_BT}{E_F}\right)^2+\cdots\right].
  \label{eq:muT}
\end{equation}
Expanding \(q_t^2(E)\) about \(\mu(T)\) rather than \(E_F\) adds a term
proportional to \(\partial q_t^2/\partial E|_{\mu}\) to
Eq.~\eqref{eq:qtLowT}. From the parabolic dispersion of Sec.~\ref{sec:micro}
one finds
\begin{equation}
  \frac{\partial q_t^2}{\partial E}
  = -\frac{2m}{\hbar^2}
  \frac{(\sqrt{u}-\sqrt{v})^2}{\sqrt{uv}}
  < 0,
  \label{eq:d1qt}
\end{equation}
so both \(\partial^2 q_t^2/\partial E^2\) and the chemical-potential term are
negative. The sign \(dn/dT>0\) is therefore unchanged; the chemical-potential
correction only increases the magnitude of the low-temperature coefficient.

The sign structure derived in Sec.~3 is unaffected: \(\alpha\beta<0\) still
selects \(|n|\ge1\), while \(\alpha\beta>0\) selects \(|n|\le1\), because the
triangle inequality on the instantaneous momenta holds event by event; the
thermal average only smooths the magnitude.

\subsection{Sign and magnitude of the thermal correction}

Using the parabolic dispersion \(k_j(E)=\sqrt{2m(E-V_j)/\hbar^2}\) of
Sec.~\ref{sec:micro}, with \(u=E-V_1\), \(v=E-V_2\), and \(W=V_2-V_1\), one
finds
\begin{equation}
  q_t^2(E)=\frac{2m}{\hbar^2}
  \left(\sqrt{u}-\sqrt{v}\right)^2,
  \qquad
  \frac{\partial^2 q_t^2}{\partial E^2}
  = -\frac{m W^2}{\hbar^2\,u^2\sqrt{uv}} < 0.
  \label{eq:d2qt}
\end{equation}
Thus \(\delta\langle q_t^2\rangle_T<0\), and Eq.~\eqref{eq:nLowT} gives
\(dn/dT>0\) in the \(n\ge1\) branch. This sign is consistent with the measured
positive \(dn/dT\) of Si and Ge in the near- and mid-infrared
\cite{li1980,frey2006}.

It should be stressed that no precise \(n(T)\) can be predicted at this stage.
The parabolic dispersion is a simplification; real media have anisotropic band
structures, and the particle--photon interaction vertices are not specified.
Without a concrete microscopic model for \(V_1,V_2\), the effective mass, and
the coupling, Eq.~\eqref{eq:nT} should be read as a statistical consistency
framework rather than a predictive formula. The measured temperature
dependence of Si and Ge is dominated by band-gap shrinkage and thermal
expansion, whereas the present mechanism is the thermal broadening of the
particle occupation; for intrinsic Si at room temperature the carrier
concentration is very low, and the model is more relevant to heavily doped,
degenerate semiconductors. In addition, lightly and heavily doped Si show a
negative \(dn/dT\) in the long-wavelength mid-infrared, opposite to the sign
found here. These observations indicate that the single-mechanism Fermi--Dirac
expression Eq.~\eqref{eq:nT} captures at most one contribution to \(n(T)\).

\begin{figure}[t]
\centering
\includegraphics[width=\textwidth]{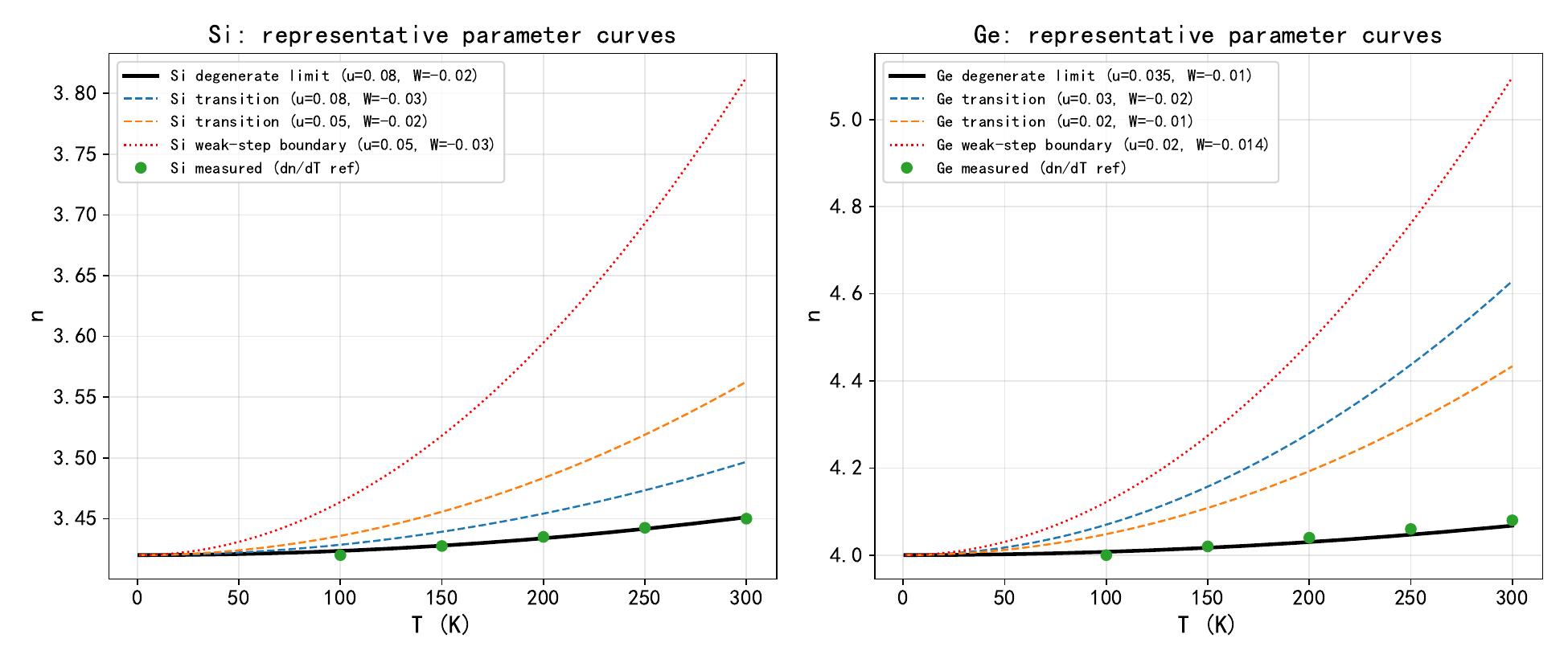}
\caption{Representative model curves for Si (left) and Ge (right), computed
from Eq.~\eqref{eq:nTuvw}. Black solid: degenerate limit (\(u=0.08\)~eV,
\(W=-0.02\)~eV for Si; \(u=0.035\)~eV, \(W=-0.01\)~eV for Ge), lying close to
the measured \(dn/dT\)-linearized points (green circles). Red dotted:
weak-step boundary (\(u=0.05\)~eV, \(W=-0.03\)~eV for Si; \(u=0.02\)~eV,
\(W=-0.014\)~eV for Ge), where the Sommerfeld expansion becomes marginal.
Dashed curves: intermediate parameter transitions. The upper curves indicate
the breakdown of the small-\(k_BT/u\), weak-step regime rather than
quantitative predictions.}
\label{fig:si-ge-curves}
\end{figure}

Eliminating the effective mass between Eq.~\eqref{eq:d2qt} and
\(q_t^2(E_F)\), the low-temperature expression Eq.~\eqref{eq:nLowT} becomes
\begin{equation}
  n(T)\simeq n_0\left[
  1+\frac{\pi^2}{24}(k_BT)^2
  \frac{W^2}
  {u^2\sqrt{uv}\,(\sqrt u-\sqrt v)^2}
  \right],
  \label{eq:nTuvw}
\end{equation}
with \(v=u+W>0\). Eq.~\eqref{eq:nTuvw} is the expression plotted in
Fig.~\ref{fig:si-ge-curves}. The degenerate-limit curves (black solid)
correspond to \(u=0.08\)~eV, \(W=-0.02\)~eV (Si) and \(u=0.035\)~eV,
\(W=-0.01\)~eV (Ge); the weak-step boundary curves (red dotted) correspond to
\(u=0.05\)~eV, \(W=-0.03\)~eV (Si) and \(u=0.02\)~eV, \(W=-0.014\)~eV (Ge),
where the Sommerfeld expansion becomes marginal.

Table~\ref{tab:si-ge} summarizes a rough evaluation of Eq.~\eqref{eq:nLowT}
using the band parameters of Si and Ge. The characteristic energy
\(u=E_F-V_1\) is the Fermi level measured from the potential bottom of
medium 1; its range reflects typical degenerate doping concentrations
(\(N_D\sim10^{19}\)--\(10^{20}\,\mathrm{cm^{-3}}\)), for which \(E_F\) lies a
few tens of meV above the band edge. It is an order-of-magnitude estimate,
not a value derived from a specific doping level. Germanium has a smaller gap
(0.66~eV vs 1.12~eV) and a larger \(n(0)\) (4.0 vs 3.4), so the
statistical correction is larger for Ge than for Si by a factor of order two
to three. This ordering is consistent with the measured ratio
\((4.0\times10^{-4})/(1.5\times10^{-4})\approx2.7\) \cite{li1980}. The
estimate should be read as an order-of-magnitude consistency check, not a
quantitative prediction, because \(u,v,W\) are not fixed microscopically and
the Sommerfeld expansion is marginal at room temperature.

\begin{table}[t]
\centering
\caption{Rough statistical estimate of \(dn/dT\) for Si and Ge from
Eq.~\eqref{eq:nLowT}, compared with measured near- to mid-infrared values
\cite{li1980,frey2006}. Here \(u=E_F-V_1\) is the Fermi energy measured from
the potential bottom of medium 1; its range reflects typical degenerate
doping concentrations (\(N_D\sim10^{19}\)--\(10^{20}\,\mathrm{cm^{-3}}\)),
not a specific sample. The estimate is an order-of-magnitude consistency
check, not a quantitative fit.}
\label{tab:si-ge}
\begin{tabular}{lcc}
\hline
Parameter & Si & Ge \\
\hline
\(n(0)\) & 3.4 & 4.0 \\
\(m^*/m_e\) & 0.26--0.30 & 0.12--0.22 \\
Band gap / characteristic \(u\) & 1.12~eV \(\to u\sim0.03\)--\(0.08\)~eV
  & 0.66~eV \(\to u\sim0.02\)--\(0.03\)~eV \\
Estimated \(dn/dT\) (\(\mathrm{K^{-1}}\))
  & \((0.8\)--\(2.0)\times10^{-4}\)
  & \((2.5\)--\(5.0)\times10^{-4}\) \\
Measured \(dn/dT\) (\(\mathrm{K^{-1}}\))
  & \(1.5\times10^{-4}\) \cite{li1980}
  & \(4.0\times10^{-4}\) \cite{li1980} \\
\hline
\end{tabular}
\end{table}

\subsection{Consistency with the momentum deficit}

The thermal average of the macroscopic momentum deficit is
\begin{equation}
  \langle\mathbf{P}_a\rangle_T
  = \hbar\sum_{j}^{N_t}\langle\mathbf{q}_t\rangle_T
  + \hbar\sum_{j}^{N_r}\langle\mathbf{q}_r\rangle_T,
  \label{eq:paT}
\end{equation}
which is the temperature-dependent counterpart of Eq.~\eqref{eq:pamicro}. In
the \(T\to0\) limit, Eq.~\eqref{eq:paT} reduces to
Eq.~\eqref{eq:pamicro}; at finite \(T\), the broadening of
\(\langle\mathbf{q}_t\rangle_T\) measures the extra momentum exchanged with
thermally excited particle-hole pairs. This provides a concrete statistical
meaning to the momentum exchange with the medium discussed in Sec.~4.

\section{Conclusion}

The momentum-space ratio \(\mathcal{R}\) reduces to \(n=c/v\) in the special
case \(\alpha=1,\beta=-1,\gamma=0\) with energy balance
\(P_t v=P_i c-P_r c\). This equality is a scalar restatement of tangential
wave-vector conservation combined with the Minkowski momentum definition, not
an independent derivation of Snell's law. Momentum-based proofs of the
vectorial laws already exist \cite{bhattacharjee2005,bhattacharjee2009} and
rest on the same tangential conservation \cite{bornwolf}. The sign of
\(\alpha\beta\) fixes the coherence branch: \(\alpha\beta>0\) gives
\(|n|\le1\), \(\alpha\beta<0\) gives \(|n|\ge1\). The triangle inequality
restricts the special case to \(n\ge1\); the \(n<1\) branch requires momentum
exchange with the medium, described by \(\mathbf{P}_a\) and realized in the
microscopic photon--particle exchange model. Treating the medium particles as
fermions yields the Fermi--Dirac statistical refractive index \(n(T)\) of
Eq.~\eqref{eq:nT} and its low-temperature Sommerfeld correction
Eq.~\eqref{eq:nLowT}; under the parabolic dispersion the second derivative
Eq.~\eqref{eq:d2qt} is negative, giving \(dn/dT>0\), and the explicit
dimensionless form Eq.~\eqref{eq:nTuvw} reproduces the curves of
Fig.~\ref{fig:si-ge-curves}. The estimated ordering Ge \(>\) Si, from the
smaller gap and larger \(n(0)\) of Ge, is consistent with measured
near-infrared values (Table~\ref{tab:si-ge}), while long-wavelength data show
the opposite sign. Because the band dispersion and the particle--photon
interaction are not specified, the present expression is a statistical
framework rather than a validated quantitative prediction. The negative-index
branch is a sign choice within the same \(\alpha\beta<0\) branch and requires
additional medium conditions. The ratio is best regarded as a momentum-space
bookkeeping device rather than a new law of refraction.

\end{document}